\pdfoutput=1
\documentclass[11pt,a4paper]{article}
\usepackage[T1]{fontenc}
\usepackage{lmodern}
\usepackage[utf8]{inputenc}
\usepackage[margin=25mm]{geometry}
\usepackage{graphicx,amsmath,amssymb,booktabs,tabularx,array,float,textcomp}
\usepackage{subfig}
\usepackage[numbers,sort&compress]{natbib}
\usepackage[hidelinks]{hyperref}
\usepackage{microtype}
\newcolumntype{C}{>{\centering\arraybackslash}X}
\DeclareUnicodeCharacter{2122}{\texttrademark}
\DeclareUnicodeCharacter{00D7}{\ensuremath{\times}}
\DeclareUnicodeCharacter{00B5}{\textmu}

\date{}
\title{Influence of Femtosecond Laser Texturing on the Tribological Behavior of DLC Coatings}
\author{\makebox[0pt][c]{\resizebox{0.98\textwidth}{!}{\normalsize Vitor Oliveira\textsuperscript{1,2,*}\,\href{https://orcid.org/0000-0002-1757-4524}{\textsuperscript{ORCID}}, Rodrigo Soares\textsuperscript{1}, António Jorge Silvestre\textsuperscript{1,2}, Amélia Almeida\textsuperscript{2,3} and João Oliveira\textsuperscript{4,5}}}}
\hypersetup{pdftitle={Influence of Femtosecond Laser Texturing on the Tribological Behavior of DLC Coatings},pdfauthor={Vitor Oliveira, Rodrigo Soares, António Jorge Silvestre, Amélia Almeida and João Oliveira}}
\begin{document}
\maketitle
\begin{center}\small
\textsuperscript{1}\,Department of  Física, Instituto Superior de Engenharia de Lisboa (ISEL), Universidade Politécnica de Lisboa (UPL);  \url{voliveira@adf.isel.ipl.pt}~(R.S.); \url{antonio.silvestre@isel.pt}~(A.J.S.) 
\\
\textsuperscript{2}\,Center of Physics and Engineering of Advanced Materials (CeFEMA), Laboratory of Physics for Materials and Emergent Technologies (LaPMET); \url{amelia.almeida@tecnico.ulisboa.pt} \\
\textsuperscript{3}\,Department of Engenharia Química, Instituto Superior Técnico (IST), Universidade de Lisboa (UL) \\
\textsuperscript{4}\,Department of Engenharia Mecânica, Universidade de Coimbra (UC); \url{joao.oliveira@dem.uc.pt} \\
\textsuperscript{5}\,Centre for Mechanical Engineering, Materials and Processes (CEMMPRE)\\[4pt]
Correspondence: \url{vitor.oliveira@isel.pt}
\end{center}
\begin{abstract}
Diamond-like carbon (DLC) coatings stand out for their high hardness, wear resistance, and low friction coefficient. These properties make DLC coatings highly suitable for a wide range of applications, including protective and wear resistant coatings. The functional performance of DLC coatings can be significantly improved by applying surface texturing techniques. In this context, the aim of the present study is to investigate the tribological behavior of DLC coatings nanotextured using pulsed femtosecond laser radiation. The textured surfaces consisted of a combination of microscale asperities located at the center of the laser tracks and sub-micron laser-induced periodic surface structures (LIPSS) formed in the peripheral regions. Tribological tests were performed on polished and textured samples, in air, using a ball-on-plate tribometer to evaluate the friction coefficient. When the sliding direction is perpendicular to the laser tracks, the coefficient of friction (COF) initially decreases to approximately 0.16 before increasing 
 gradually to values above 0.20. Conversely, when sliding parallel to the tracks, the COF shows no initial difference; however, after approximately 150 s, it drops to approximately 0.16 before gradually increasing toward the end of the test. Furthermore, the laser-textured films yielded a higher COF than the polished surfaces in dry sliding tests.
This increase is probably due to the partial disruption of the DLC films at the center of the laser tracks, which undermined the expected texturing benefits of debris entrapment and reduced contact area.
\end{abstract}

\section{Introduction}
Diamond-like carbon (DLC) is an amorphous form of carbon with a significant fraction of tetrahedral sp3 bonds. Some of its properties are similar to those of diamond because of the presence of diamond-like bonds. DLC coatings stand out for their high hardness and wear resistance, low friction coefficient, and~chemical inertness~\citep{robertson2002, erdemir2006}. 
As a result, DLC coatings are widely employed as protective surface coatings for biomedical implants ~\citep{zia2023} and automotive components~\citep{lawes2007,vahidi2021}.

The functional performance of DLC coatings can be significantly improved by applying surface texturing techniques. Patterning of a surface at the microscale size has long been recognized as an efficient route to improve the mechanical properties of surfaces and, namely, to~decrease their coefficient of friction (COF)~\citep{wakuda2003}. Specifically, these micro- and nanoscale surface features act as micro-traps for wear debris, preventing third-body abrasion while reducing the real area of contact between sliding interfaces. Furthermore, when operating in lubricated regimes, such patterns serve as micro-reservoirs that retain lubricant and generate additional hydrodynamic lift~\citep{lu2020}. As~a result, patterning of DLC films for tribological applications has been investigated by several authors~\citep{corbella2011, zhao2013}. In~this way, DLC’s advantageous properties could be combined with those of nanopatterned/textured~\mbox{surfaces}. 

Since laser surface texturing (LST) allows creating a variety of surface nano and microstructures, with~excellent control of the shape and size of the patterns, some attempts have been made to improve DLC coating properties using this method~\citep{etsion2005, dufils2017, he2015}. 
Niu~et~al.\citep{niu2026} investigated the influence of the processing sequence between laser surface texturing and DLC deposition on the tribological behavior of 45-steel, showing that texturing prior to coating deposition outperforms post-deposition laser texturing because ablating an already deposited DLC film disrupts coating continuity and exposes the substrate, whereas an intact coated texture traps wear debris, retains lubricant, and~delays coating failure. In~these studies, pulse duration was identified as one of the most important parameter governing the resulting coating’s structure. Longer pulses and higher intensity lead to graphitization, spallation and evaporation, creating swelling, delamination, and~removal of the DLC film, and, thus, are not suitable for patterning/structuring of DLC films~\citep{kononenko2005}. In~contrast, femtosecond LST has emerged as a promising technology for a very controllable generation of fine and precise structures, both at micron- and sub-micron scale. Femtosecond lasers are particularly advantageous for thin films applications because they allow creating a wide range of surface textures and, due to their high intensity and extremely short interaction time, melting is significantly reduced, leading to improved accuracy, better control of the process and negligible surface contamination ~\citep{bonse2018, cermak2022}. When surfaces are treated with femtosecond laser pulses at fluences slightly above the material ablation threshold, a~texture consisting of approximately parallel ripples, known as Laser-induced periodic surface structures (LIPSS), forms in a wide variety of materials
\citep{vorobyev2013}. LIPSS affect surface properties such as wettability~\citep{cunha2013}, light reflectivity and transmittance~\citep{vorobyev2011}, and~the material's tribological behaviour, in~particular its friction coefficient~\citep{yasumaru2008}. Mizuno~et~al.~\citep{mizuno2006} found that LIPSS reduce the friction of DLC coatings. Similar results were obtained by Pfeiffer~et~al.~\citep{pfeiffer2013} in steel specimens coated with tetrahedral amorphous carbon films. In~both cases, the~decrease of friction was explained by the reduction of the adhesion contribution to the friction force, due to the decrease of the real contact area. Rathmann and co-workers also reported that coated nanotextures enhance the tribological behaviour of DLC under water lubrication~\citep{rathmann2022}. However, the~tribological effectiveness of textured DLC coatings depends heavily on geometric parameters such as pattern periodicity, depth, and~orientation relative to the sliding direction~\citep{rosenkranz2021}. 
Similarly, Li~et~al.\citep{li2024} examined femtosecond laser-fabricated micro-grooved structures across multiple sliding angles under boundary lubrication with additive-containing oil, showing that groove geometry, sliding orientation, and~debris entrapment influence tribofilm formation and friction reduction. While prior works have primarily focused on uniform LIPSS, isolated micro-dimples, or~lubricated contacts, less attention has been given to how hierarchical topography influences friction. Accordingly, the~objective of the present study was to investigate the influence of hierarchical surface textures produced by femtosecond laser irradiation (microscale tracks with peripheral sub-micron LIPSS) on the frictional behaviour of DLC coatings under unlubricated dry sliding~conditions.

\section{Materials 
 and~Methods}

\subsection{DLC~Films}

 DLC films about 1.2 \textmu m 
 thick were deposited with a HiPIMS Cyprium™ plasma generator from Zpulser Inc. 
 The~DLC films were deposited in Si substrates for 60 min in pure Ar + Ne plasma, with~substrate biasing at $-$80 V and a deposition pressure of 0.8~Pa. To~enhance the DLC films' adhesion to the substrates, a~Cr layer ($\sim$400 nm) was first deposited on the substrates surface followed by a CrN support layer ($\sim$400 nm). Pure graphite (99.95\%) and chromium (99.99\%) square targets with dimensions of \mbox{150 × 150 mm} and 10 mm thick were used for film and adhesion layer deposition, respectively. 
The main properties of the pristine DLC films are summarized in Table~\ref{main_properties}, with~further details available in~\citep{ferreira2018}.

\begin{table}[!htbp] 

\caption{Main properties of the pristine DLC~films.}
\begin{tabularx}{\textwidth}{CC}
\toprule
\textbf{Property}	& \textbf{Value}\\
\midrule
Roughness (S\textsubscript{a})	& 4.6~nm	\\
Hardness	& 14~GPa   \\
Young modulus	& 205~GPa   \\
\bottomrule
\end{tabularx}
\label{main_properties}
\end{table}

\subsection{Laser~Processing}
The laser treatments were carried out by the direct writing technique, using a Yb:KYW chirped-pulse regenerative amplification laser system, with~a central wavelength of 1030~nm, pulse duration at full width at half maximum (FWHM) of 500 fs and a Gaussian intensity distribution in the cross-section of the beam. The~laser beam was focused by a 15 cm focal length lens on a plane above the surface of the specimen, leading to a spot size with a ($1/e^2$) radius of $w_0\approx$170 \textmu m at the sample plane. The~polarization direction of the laser beam was controlled by a half-wave plate. 
Based on preliminary inspection of laser-treated test samples, the~pulse energy was set slightly above the ablation threshold to promote laser-induced periodic surface structures (LIPSS) on the diamond-like carbon (DLC) films.

The laser treatments were performed by moving the samples under the stationary laser beam using a computer-controlled XYZ stage. 
An average pulse energy of 125 \textmu J (corresponding to a peak fluence of $F_0 = 2E_p / \pi w_0^2 \approx 0.28\ \text{J/cm}^2$) and a pulse repetition rate of $f_r=$1 kHz were used. 
This pulse energy was chosen, based on preliminary inspection of laser-treated test samples, to~sit slightly above the ablation threshold, promoting the formation of LIPSS on the DLC films.
Linear tracks are first created by moving the stage in the XX direction at $v=$5 mm/s under the stationary laser beam, giving an effective pulse overlap along the scan direction of about $\left[1-(v/2f_r w_0)\right]\approx98.5\%$.
After completion of one track, the~sample is displaced in the YY direction and then scanned again in the XX direction. 
Consecutive laser tracks were partially overlapped by moving the specimen by a hatch distance of $h$ = 50 \textmu m in the YY direction, corresponding to an effective lateral beam overlap of approximately $[1 - (h/2w_0)] \approx 85.3\%$. Note that this refers to overlap of the $1/e^2$ laser beam profile ($2w_0$ = 340 \textmu m), whereas the localized ablated track width ($\sim$20 \textmu m) is smaller than the 50 \textmu m pitch, so adjacent ablated track do not overlap~directly.

\subsection{Tribological~Tests}
The tribological testing was performed in reciprocating ball-on-plate configuration, using a Multifunctional Tribometer MFT-5000. The~counterbodies were 10 mm diameter 100Cr6 steel balls. The~tests were performed at an applied load of 10 N (nominal contact stress of $\approx$1 GPa) under dry sliding conditions in a protective atmosphere at room temperature  for 32 min, corresponding to 15,360 complete reciprocating cycles. The~reciprocating frequency and the stroke length were 8 Hz and 6 mm, respectively, resulting in an average sliding speed of 0.096 m/s. 
Three tests were performed for each condition and each surface condition was subsequently evaluated by white light interferometry (WLI) and scanning electron microscopy (SEM).
 Multiple cross-sectional profiles were extracted along each wear scar to determine the mean scar depth and~width. 

\section{Results}

\subsection{Surface Morphology of the Laser Treated~Films}

\begin{figure}[!htbp]
\centering
\subfloat[\centering]{\includegraphics[width=0.48\linewidth]{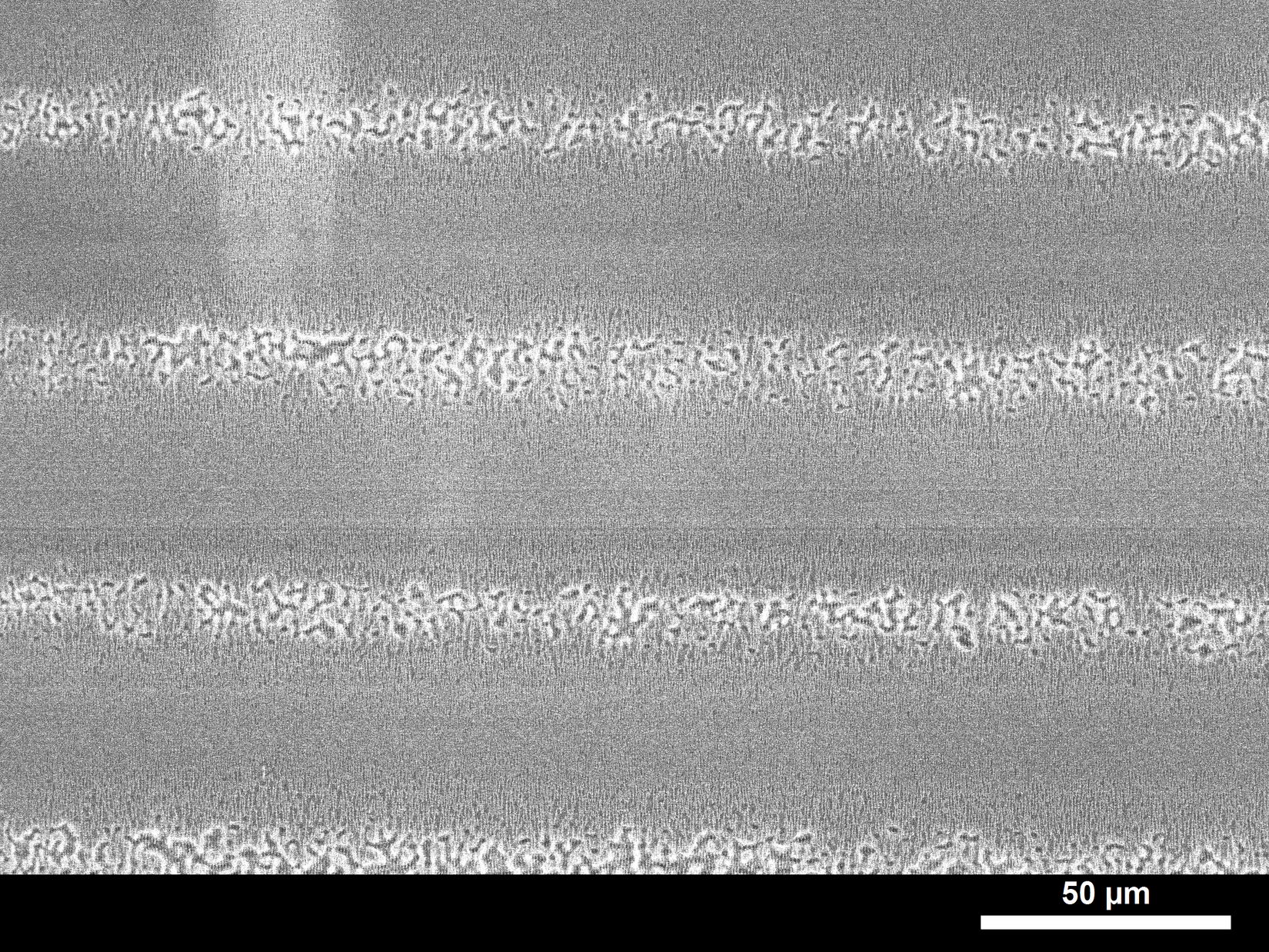}}\hfill%
\subfloat[\centering]{\includegraphics[width=0.48\linewidth]{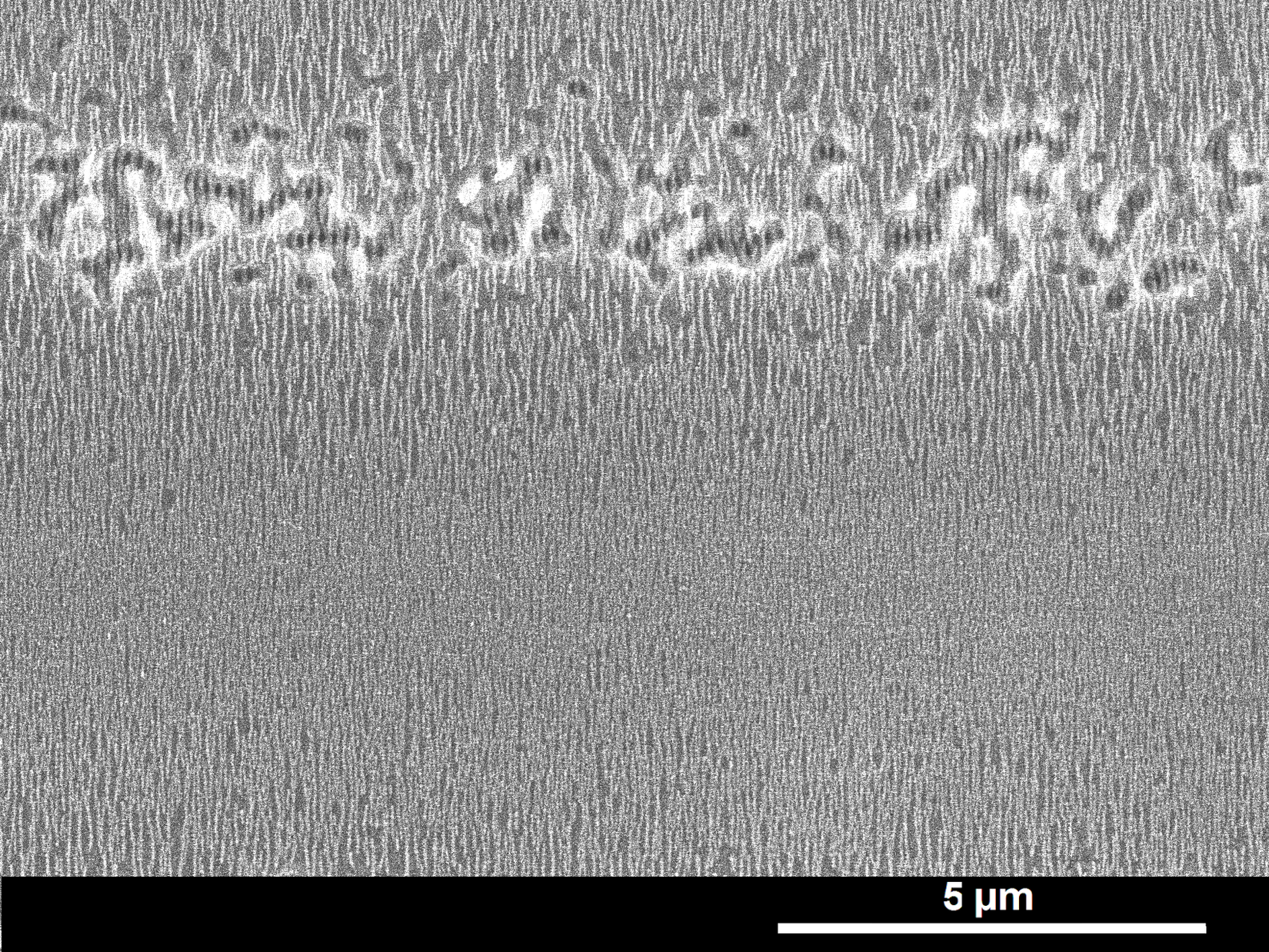}}
\caption{SEM micrographs of DLC coatings after femtosecond laser processing: (\textbf{a}) laser ablated tracks formed by scanning the sample under the stationary laser beam; (\textbf{b}) detail of the irradiated area showing irregular micro-asperities at the center of the ablated tracks and LIPSS in the surrounding~regions.}
\label{SEM_surface}
\end{figure}

\begin{figure}[!htbp]
\centering
{\includegraphics[width=0.78\linewidth]{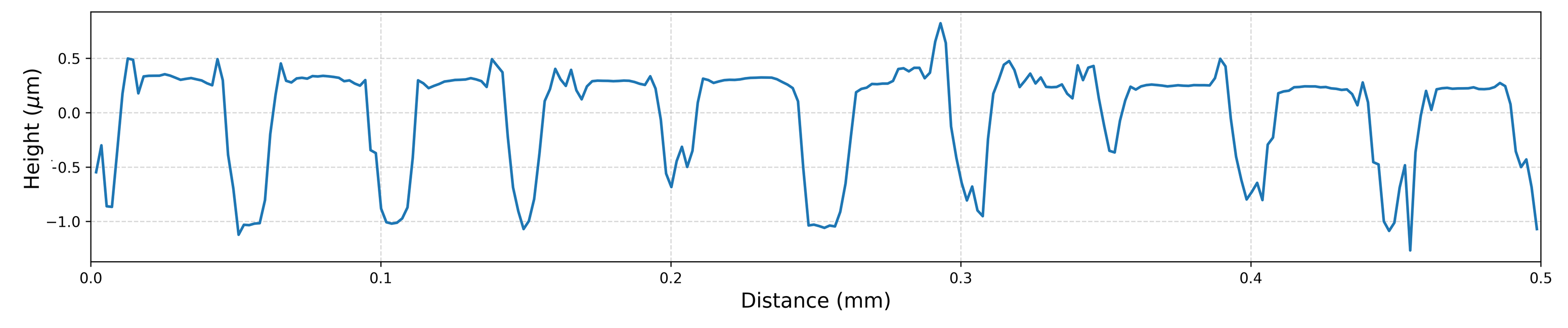}}

\caption{Representative WLI surface profile of laser tracks on a DLC~film.}
\label{profile_surface}
\end{figure}

The SEM micrographs in Figure~\ref{SEM_surface} illustrate the surface textures created by the femtosecond laser treatment. Due to the Gaussian intensity profile of the laser beam, the~laser-treated region exhibits a central ablated track approximately 20 µm wide with a slightly higher depth, resulting in a surface with periodic undulations with an average spatial period of approximately 50 µm — corresponding to the distance between adjacent laser passes (Figure~\ref{SEM_surface}a). 
In the center of the ablated laser tracks, parts of the DLC film are disrupted and partially removed by laser treatment, leading to the formation of microscale asperities (Figure~\ref{SEM_surface}b). 
On the other hand, at~the periphery of the tracks, the~surface exhibits sub-micron LIPSS distributed unevenly across the irradiated area (Figure~\ref{SEM_surface}b).
Because the $1/e^2$ beam radius ($w_0$ = 170 \textmu m) greatly exceeds the 50 \textmu m pitch, overlapping Gaussian beam wings subject these regions to a lower local fluence than at the track centers, promoting LIPSS formation.
The LIPSS are aligned perpendicularly to the polarization direction of the laser beam, which, in~this case, coincides with the direction of the laser tracks.
Together, these multiscale features produce a hierarchical surface topography in which the peripheral LIPSS and central asperities modify the real contact area, potentially enhancing the frictional performance of the treated surfaces. 
The WLI surface profiles presented in Figure~\ref{profile_surface} show that the ablated tracks reach depths of up to approximately 1.2~\textmu m—comparable to the nominal DLC film thickness. As~a result, the~material exposed within the deepest track regions may consist of remaining (partially ablated) DLC as well as the underlying CrN~interlayer.

\subsection{Friction~Coefficient}
\begin{figure}[!htbp]
\centering
{\includegraphics[width=0.78\linewidth]{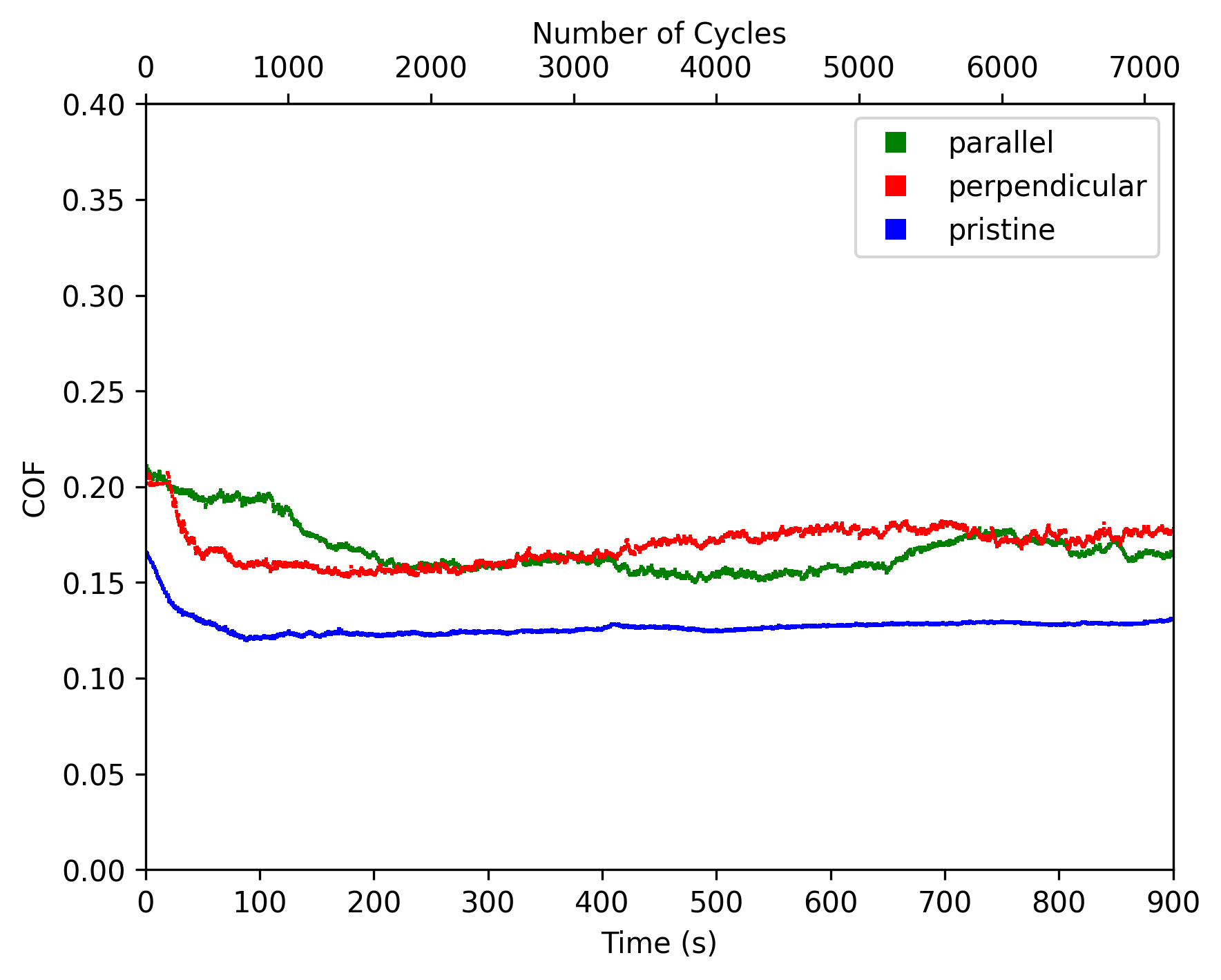}}

\caption{Evolution of the COF over time for laser-textured specimens tested parallel and perpendicular to the laser tracks, compared against the pristine DLC film as a~baseline.}
\label{COF_time}
\end{figure}

Figure~\ref{COF_time} illustrates the variation in the COF for laser-treated and untreated DLC surfaces. 
For clarity, only the first 15 min of a representative curve per condition are plotted, as~curves remained stable thereafter. All other tested curves exhibited similar behavior.
For the laser-treated samples, the~sliding direction was maintained either perpendicular or parallel to the laser tracks. After~the initial few cycles, the~untreated (pristine) DLC film exhibited a relatively stable COF of approximately 0.13. When the sliding direction is kept perpendicular to the laser tracks, the~COF initially decreases, reaching approximately 0.16, and~subsequently increases gradually to around 0.20. When the sliding direction is parallel to the laser tracks, no significant difference is observed at the beginning of the test. However, after~about 150 s ($\approx$1200 cycles), a~reduction in the COF is observed, reaching approximately 0.16. As~with the perpendicular configuration, a~gradual increase of the COF is also observed towards the end of the test.
Over the first 15 min (900 s), the~mean COFs calculated across all trials were $0.13 \pm 0.01$ for the untextured DLC coating, $0.18 \pm 0.02$ for sliding parallel to the tracks, and~$0.19 \pm 0.02$ for sliding perpendicular to them, indicating that laser texturing increased both friction and~variability.

\subsection{Wear~Scars}
\begin{figure}[!htbp]
\centering
\subfloat[\centering]{\includegraphics[width=0.78\linewidth,height=0.15\textheight,keepaspectratio]{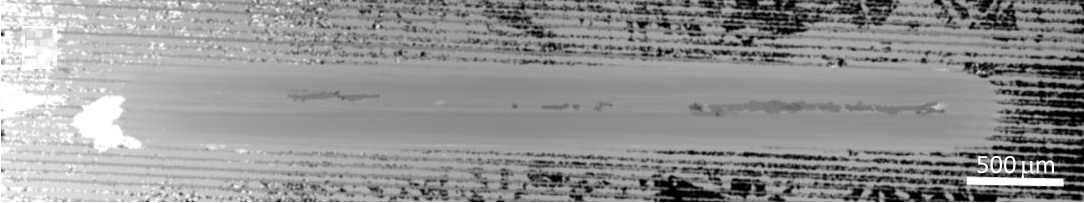}}\\
\subfloat[\centering]{\includegraphics[width=0.78\linewidth,height=0.15\textheight,keepaspectratio]{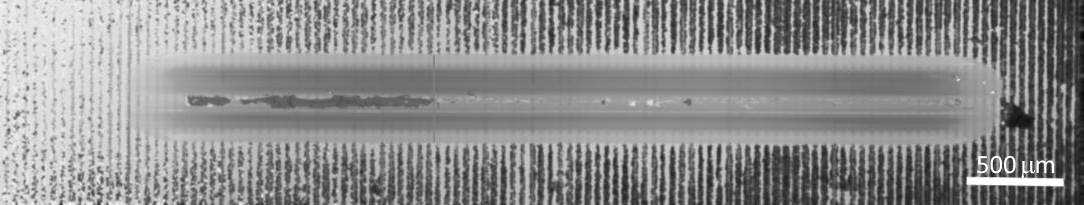}}\\
\subfloat[\centering]{\includegraphics[width=0.78\linewidth,height=0.15\textheight,keepaspectratio]{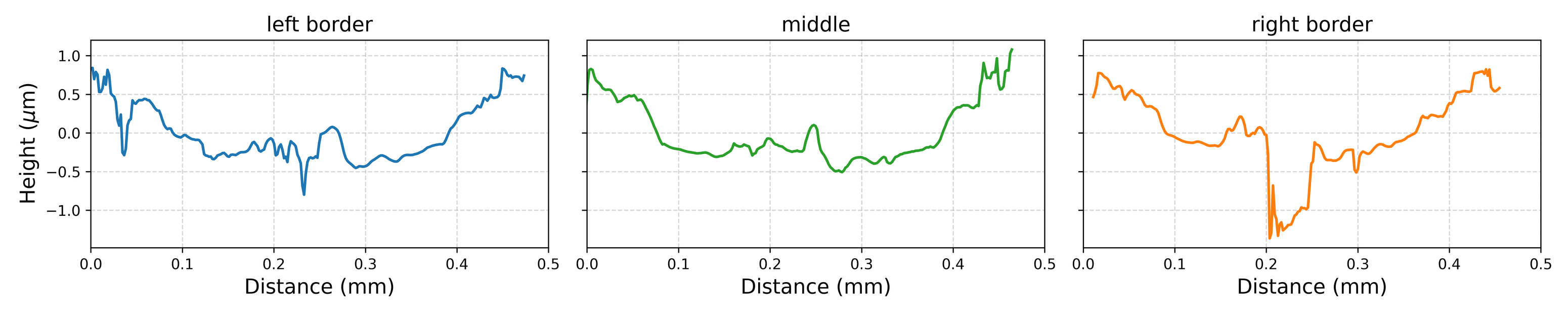}}\\
\subfloat[\centering]{\includegraphics[width=0.78\linewidth,height=0.15\textheight,keepaspectratio]{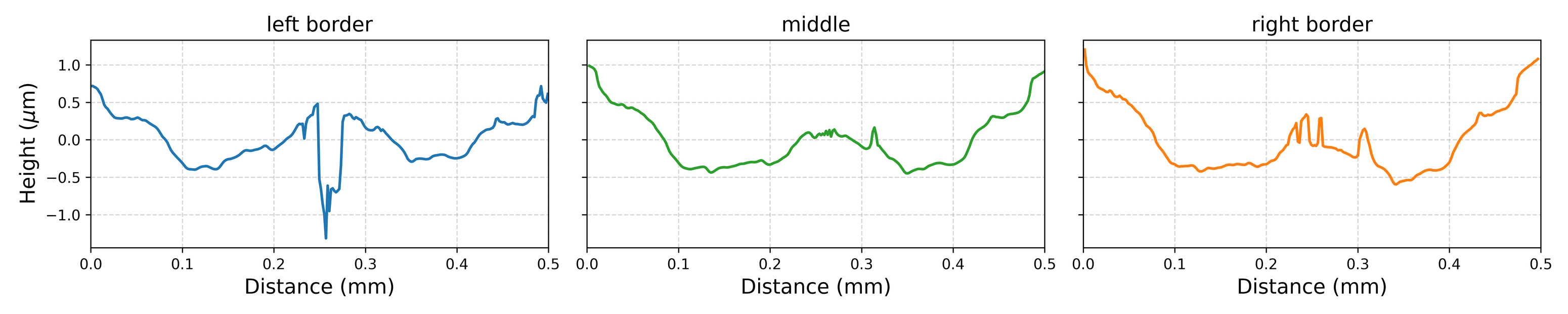}}
\caption{
Optical micrographs of wear scars on laser-textured surfaces tested with sliding directions (\textbf{a}) parallel and (\textbf{b}) perpendicular to the laser tracks, alongside cross-sectional wear-track profiles at three positions (left border, middle, right border) for (\textbf{c}) parallel and (\textbf{d}) perpendicular sliding.}
\label{OM_tracks}
\end{figure}

Figure~\ref{OM_tracks}a,b show optical microscopy images of the wear scars 
on the laser-textured surfaces after testing with sliding directions parallel and perpendicular to the laser tracks. In~general, the~central region of the scars exhibits a smooth morphology, along with occasional accumulation of wear debris. In~certain areas, the~coating has been partially removed, exposing localized areas of the underlying~material. 

To determine the mean depth and width of each wear scar, surface profiles were extracted across the wear track for both the parallel and perpendicular sliding directions. Three representative surface profiles are shown in Figure~\ref{OM_tracks}c,d. The~resulting mean wear-track depths and widths were $0.65 \pm 0.09$ \textmu m and $0.40 \pm 0.03\text{ mm}$ for parallel sliding, and~$0.73 \pm 0.12$ \textmu m and $0.42 \pm 0.03\text{ mm}$ for perpendicular sliding. Given a wear-scar length of approximately $4.9\text{ mm}$ for each track, estimated wear volumes of $1.3 \times 10^{-3} \text{ mm}^{3}$ and $1.5 \times 10^{-3} \text{ mm}^{3}$ were calculated for parallel and perpendicular sliding, respectively.

\begin{figure}[!htbp]
\centering
\subfloat[\centering]{\includegraphics[width=0.48\linewidth,height=0.34\textheight,keepaspectratio]{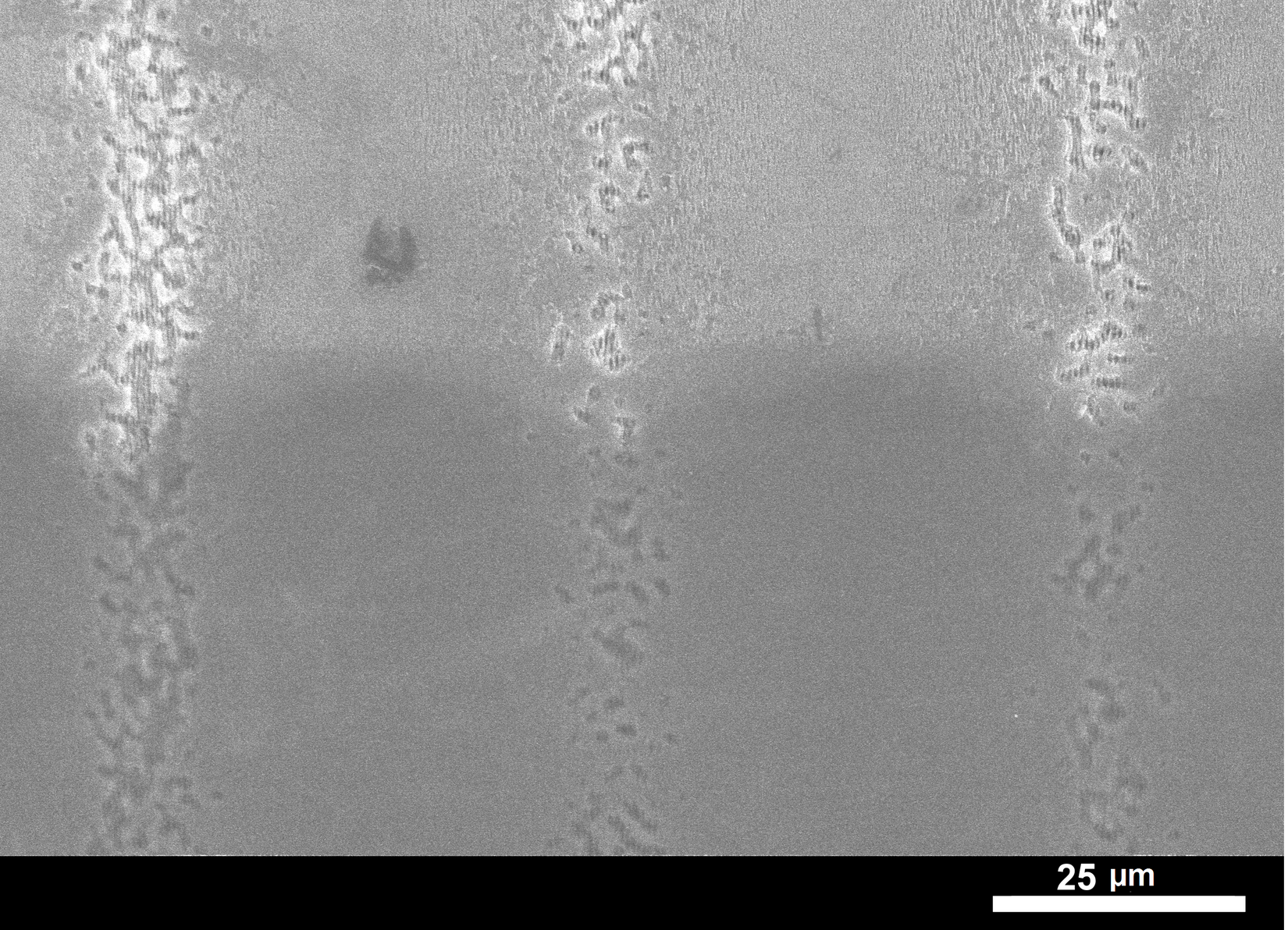}}\hfill%
\subfloat[\centering]{\includegraphics[width=0.48\linewidth,height=0.34\textheight,keepaspectratio]{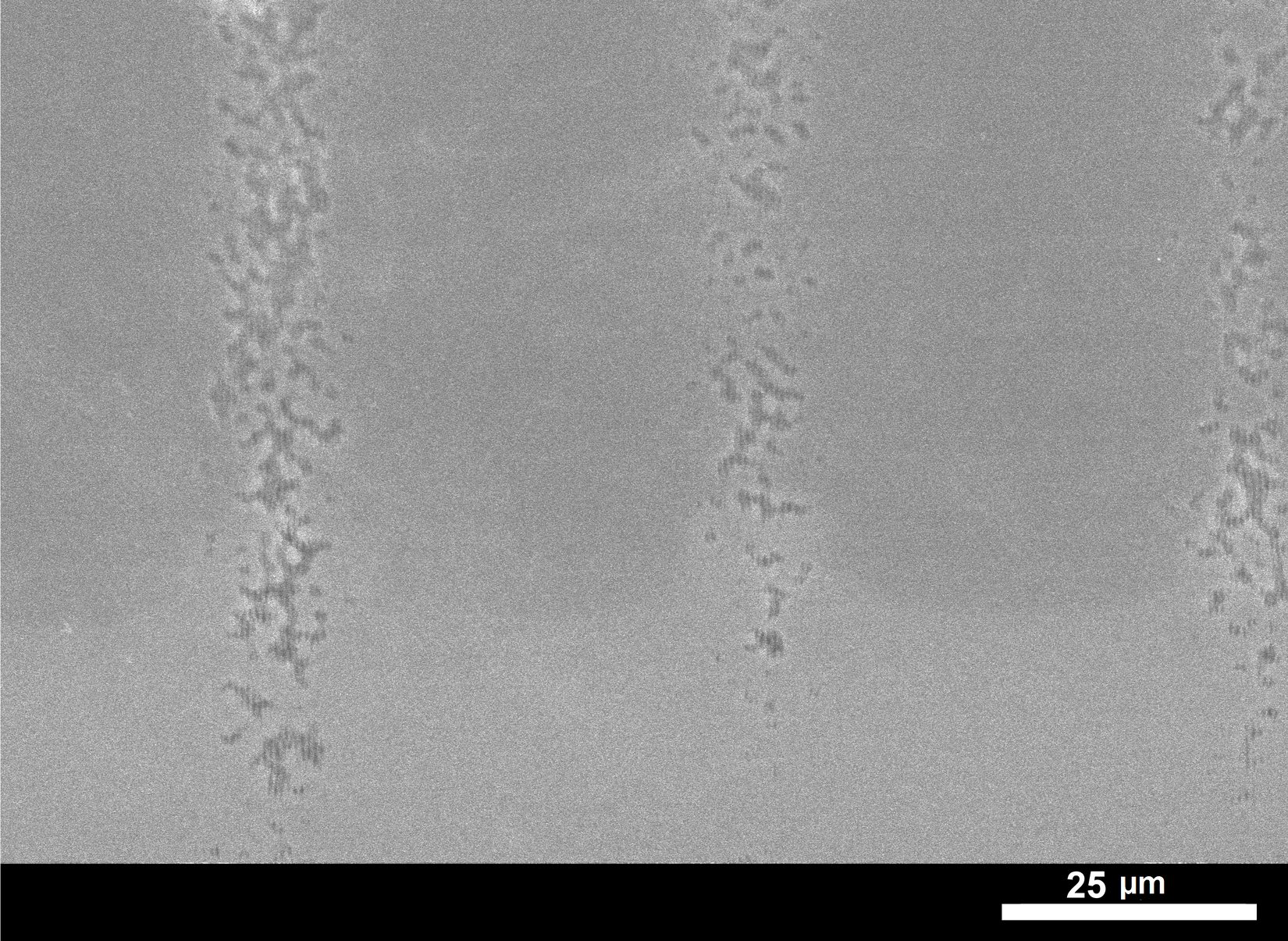}}\\
\subfloat[\centering]{\includegraphics[width=0.48\linewidth,height=0.34\textheight,keepaspectratio]{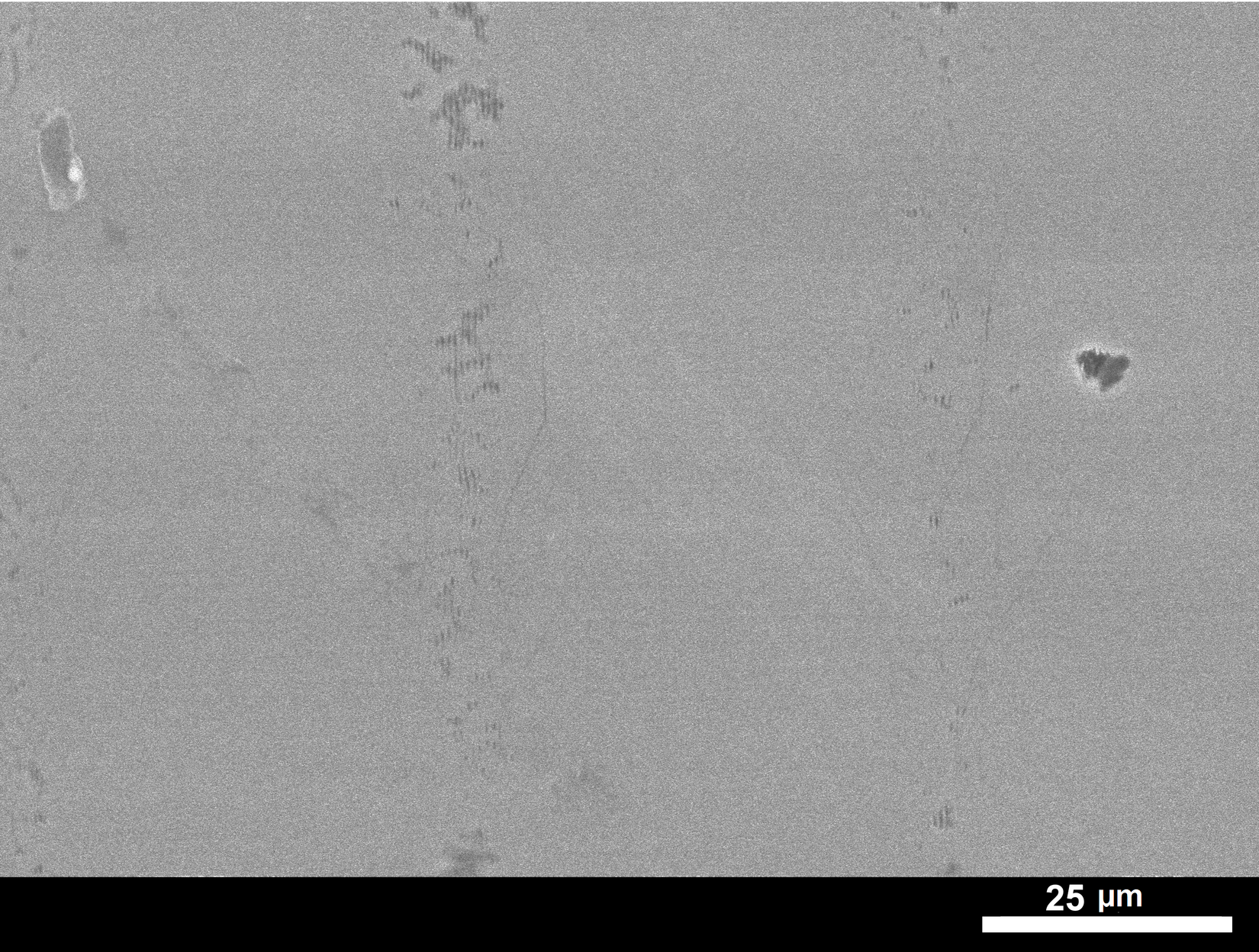}}\hfill%
\subfloat[\centering]{\includegraphics[width=0.48\linewidth,height=0.34\textheight,keepaspectratio]{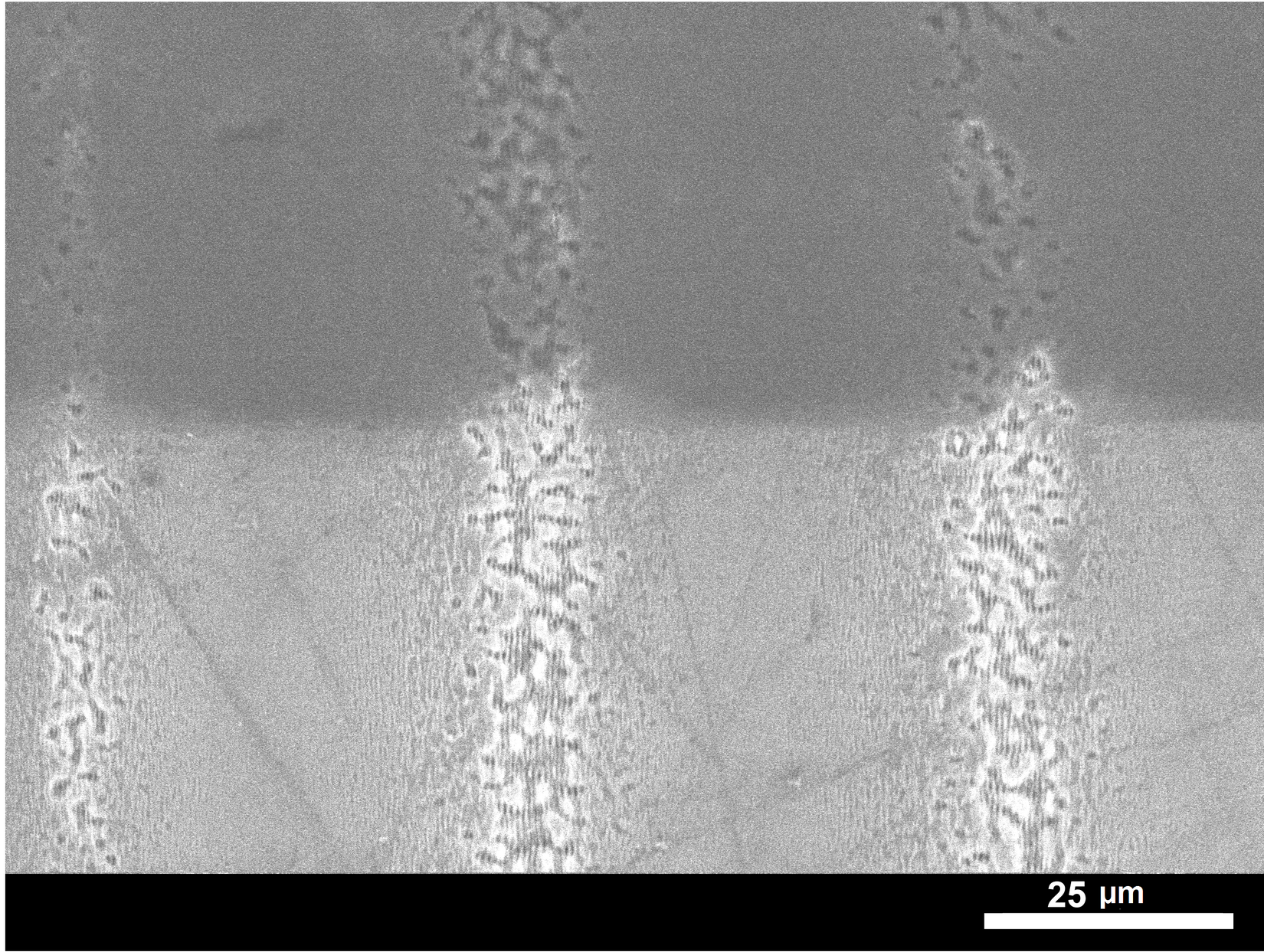}}

\caption{SEM micrographs of selected regions within the wear scars for the surface tested with the sliding direction perpendicular to the laser tracks: (\textbf{a}) top border; (\textbf{b}) peripheral region; (\textbf{c}) center; and (\textbf{d}) bottom~border.}
\label{SEM_track}
\end{figure}

Figure~\ref{SEM_track} presents SEM micrographs of selected regions at the border and in the center of the wear scars shown in Figure~\ref{OM_tracks}a. As~a result of repeated sliding (Figure~\ref{SEM_track}b,c), the~laser-induced surface features (LIPSS and micro-scale asperities) are almost eliminated from the central region of the scar, leaving behind a relatively smooth surface. By~contrast, at~the periphery and near the edges, while the LIPSS are fully removed, the~micrometer-sized asperities remain visible (Figure~\ref{SEM_track}a,d).
The complete disappearance of the sub-micron LIPSS across both regions indicates that fine periodic ripples wear away rapidly during early sliding, whereas larger asperities require more sustained contact to flatten or detach. In~the central region of the wear scars, mechanical polishing and debris compaction promote a smoother surface topography after repeated sliding. Because~the measured wear depths remain shallower than the initial laser-track depth of approximately 1.2~\textmu m, compacted wear debris likely fills and smooths the laser-textured~tracks.

\section{Discussion}

When the laser tracks are oriented perpendicular to the sliding direction, the~COF initially decreases, followed by a gradual increase towards $\sim$0.20 by the end of the test (Figure~\ref{COF_time}). 
This temporary reduction in COF during the early sliding stages may be associated with mechanisms reported in laser-textured and DLC sliding contacts~\mbox{\citep{li2024, niu2026}}: transverse tracks can reduce the real contact area at the microscopic level, acting as micro-channels that can trap and confine wear debris to limit three-body abrasion, and~interrupt continuous contact with localized pressure variations as the ball crosses the periodic tracks.
The perpendicular topography also introduces interruptions in the sliding path, resulting in a non-uniform pressure distribution. This configuration may cause momentary unloading of the contact zones as the counterbody crosses each track, effectively interrupting continuous shear and thereby contributing to the initial friction~reduction.

In contrast, when the laser tracks are oriented parallel to the sliding direction, the~COF starts around $\sim$0.20 without an immediate drop during the earliest sliding stage, likely because sliding along the tracks offers fewer transverse interruptions than across them. After~roughly 150 s (Figure~\ref{COF_time}), the~COF decreases toward $\sim$0.16 before rising slightly to $\sim$0.17–0.18.
Sliding parallel to the tracks allows the counterbody to slide along the tracks, which permits freer movement of wear debris along the tracks
rather than being trapped transversely, while progressive debris entrainment along the tracks may favor tribolayer formation~\citep{niu2026}, temporarily lowering friction.
 Across both orientations, the~increase in COF towards the end of the tribological test is consistent with the progressive wear and flattening of the laser-induced features (LIPSS and central micro-asperities), surface smoothing, debris accumulation, and~localized coating breakdown/substrate exposure observed in the wear scars (Figures~\ref{OM_tracks} and \ref{SEM_track}). Notably, the~measured average wear-scar depths (0.63 µm for parallel and 0.75 µm for perpendicular sliding) are smaller than the initial laser-track depth of approximately 1.2 µm, indicating that compacted wear debris partially fills and smooths the laser tracks during repeated~cycling.

 The results also show that the laser-textured surfaces exhibited a higher average COF compared to the untreated DLC coating.
Because the track depth ($\approx$1.2 \textmu m) is comparable to the nominal DLC thickness, this behavior is likely linked to local film disruption and partial removal along the track centers. Depending on the extent of local ablation, these regions may retain partially ablated DLC, expose the underlying CrN interlayer, or~accumulate redeposited debris, thereby increasing local contact and ploughing contributions. 
 To address this limitation, subsequent studies  should focus on optimizing laser processing parameters to reduce damage to the DLC coating while preserving the beneficial effects of surface texturing, and~incorporate quantitative chemical analysis across the textured tracks.
 Future work should also evaluate laser-textured DLC coatings for practical mechanical applications, including sliding bearings, mechanical seals, and~other tribological components, and~evaluations under different lubrication regimes and counterface materials to clarify how surface texturing and local film state govern tribological performance across varied contact~conditions.

\section{Conclusions}
In this study, femtosecond laser texturing ($w_0$ = 170 \textmu m, pulse energy $125$ \textmu J, hatch spacing 50 \textmu m, and~peak fluence $F_0 \approx 0.28\ \text{J/cm}^2$) was applied to DLC-coated surfaces to generate multiscale surface features. Because~the beam radius exceeds the 50 \textmu m pitch, the~overlapping Gaussian wings favor LIPSS formation between ablated tracks while local track centers reach depths up to $\approx$1.2 \textmu m—comparable to the nominal DLC thickness—producing $\approx$20 \textmu m-wide tracks and $\approx$50 \textmu m periodic undulations. Under~unlubricated reciprocating sliding tests, the~textured surfaces reached a minimum COF of approximately $0.16$, while showing distinct friction evolution depending on sliding orientation relative to the laser tracks. In~perpendicular sliding, the~COF initially decreased before rising gradually over the test window, whereas parallel sliding showed a delayed drop before a gradual rise, accompanied by wear-scar smoothing, LIPSS removal, and~localized coating breakdown/substrate exposure. In~contrast, the~pristine DLC coating maintained a lower average COF due to its smoother, continuous structure without laser-induced film disruption or debris. These results indicate that partial disruption of the DLC film at the laser track centers offset the potential benefits of surface texturing under dry sliding, highlighting the sensitivity of DLC tribological performance to local coating integrity and~roughness.

Future work should include chemical analysis across the $\approx$1.2 \textmu m-deep track centers to determine whether they contain remaining partially ablated DLC, exposed CrN interlayer material, or~redeposited debris, alongside quantitative wear-rate measurements. Subsequent studies should also evaluate different lubricants and counterface materials across varied contact conditions, optimize laser parameters to preserve coating integrity, and~test performance in sliding bearings, mechanical seals, and~other tribological~components.

\vspace{6pt} 

\section*{Author contributions}
Conceptualization, V.O. and J.O.; methodology, V.O., R.S. and J.O.; validation, A.J.S. and A.A.; formal analysis, V.O., J.O., A.J.S. and A.A.; investigation, V.O., R.S., J.O., A.A. and A.J.S.;  writing---original draft preparation, V.O.; writing---review and editing, J.O., A.J.S. and A.A. All authors have read and agreed to the published version of the~manuscript.

\section*{Funding}
This work was supported by the Polytechnic University of Lisbon under the project IPL/\allowbreak IDI\&CA2024/\allowbreak FemtoDLC\_ISEL and by FCT - Fundação para a Ciência e a Tecnologia under the projects UIDB/04540/2020, UIDP/04540/2020, UIDB/00285/2020 and LA/P/0112/2020.

\section*{Data availability}
The raw data supporting the conclusions of this article will be made available by the authors on request. 

\section*{Acknowledgements}
During the preparation of this manuscript, the~author used Gemini 
 (Google) in order to improve readability and language. The~authors have reviewed and edited the output and take full responsibility for the content of this~publication.

\section*{Conflicts of interest}
The authors declare no conflicts of interest. The~funders had no role in the design of the study, in~the collection, analyses, or~interpretation of data, in~the writing of the  manuscript, or~in the decision to publish the~results. 

\section*{Abbreviations}

The following abbreviations are used in this manuscript:\\

\noindent 
\begin{tabular}{@{}ll}
COF & Coefficient of friction\\
DLC & Diamond-like carbon \\
LIPSS & Laser-induced periodic surface structures \\
LST & Laser surface texturing \\
SEM & Scanning electron microscopy \\
WLI & White Light Interferometry
\end{tabular}

\end{document}